\RequirePackage[T1]{fontenc}
\documentclass[conference]{IEEEtran}
\usepackage{cite}
\usepackage{amsmath,amssymb}
\usepackage{graphicx}
\usepackage{booktabs,array,tabularx}
\usepackage{textcomp}
\usepackage{xcolor}
\usepackage[hidelinks]{hyperref}
\graphicspath{{figures/}}
\newcommand{\ExpectedTimeError}{8.33\%}
\newcommand{\ExpectedMemoryError}{7.28\%}

\newcommand{\CostRecordCount}{351,088}
\newcommand{\HoldoutCount}{40,763}
\newcommand{\LocalOperatorError}{1.33\%}
\newcommand{\CrossHardwareOperatorError}{10.60\%}

\newcommand{\CrossHardwareIterationError}{13.80\%}

\newcommand{\postsim}{PostSim}
\newcommand{\stagebaseline}{SimAI+LLMServingSim}
\newcommand{\postsimAuthors}{Daikang Kuang, Ruiyang Ma, Huijun Yu, Mingyu Yuan, Guojie Luo}
\author{\IEEEauthorblockN{\postsimAuthors}
\IEEEauthorblockA{Peking University\\
kuangdaikang@stu.pku.edu.cn, ruiyang@stu.pku.edu.cn, yuhuijun2006@gmail.com\\
mkbk.circle@gmail.com, gluo@pku.edu.cn}}

\hypersetup{
  pdftitle={PostSim: An Operator-Level Simulation Framework for Reinforcement Learning Post-Training},
  pdfauthor={\postsimAuthors},
  pdfsubject={}
}

\begin{document}
  \title{PostSim: An Operator-Level Simulation Framework for Reinforcement Learning Post-Training}
\maketitle

\begin{abstract}
Reinforcement learning (RL) practitioners need simulation to explore software and hardware
configurations for improving the efficiency of RL post-training 
without costly trials on each target system. 
Independent training and inference simulators, however, miss cross-role
interactions, while role- and layer-level models obscure the execution details
needed for accurate execution time and resource analysis.
We present PostSim, an operator-level simulation framework for complete 
synchronous RL post-training workflows, the dominant paradigm in production.  
PostSim combines operator-level execution graphs
with cross-role state and resource modeling to coordinate training and
inference simulation. Measured operator costs are scaled to support different
workloads and hardware configurations. Evaluation across workloads involving dense models,
mixture-of-experts (MoE) models, vision-language models (VLMs), and world-model-based planning
gives mean absolute relative iteration-time and peak-memory errors of
\ExpectedTimeError{} and \ExpectedMemoryError{}, respectively.
A simulation case study of a 235B MoE model on 512 H200 GPUs shows how PostSim
guides the joint selection of training and generation expert parallelism under different
inter-node bandwidth constraints to improve synchronous RL post-training efficiency.
\end{abstract}

\section{Introduction}
\label{sec:introduction}

Reinforcement learning (RL) post-training of large models couples
generation, scoring, optimization, and weight publication in an
execution iteration. These operations share devices and system state, making 
the efficiency of a complete iteration depend on how its roles execute together. 
This coupling makes system configuration a whole-iteration problem. For example,
increasing the training microbatch can improve computation efficiency but requires more
activation memory. Changing generation replicas alters weight placement and
cache capacity, as well as the destinations of updated parameters. To improve
efficiency, practitioners must jointly evaluate resource demands, computation
cost, communication cost, and the effects of parallelization.
Exploring these trade-offs through real execution is costly and requires access
to each target system. Simulation provides a way to evaluate time,
memory, and communication requirements before deployment.

Existing fine-grained simulators model training or inference in isolation. SimAI
captures distributed training, while LLMServingSim models request scheduling
and inference~\cite{simai,llmservingsim}. Running them independently, however,
does not account for the work that connects roles or the states retained
between role calls. Full post-training simulators are usually coarser-grained: 
ReaL uses layer-level models for execution-plan
search, and RLinf uses role-level models for resource placement~\cite{real,rlinf}.
These representations leave operator dependencies and intermediate 
storage within each layer or role implicit.
Resolving those details is necessary to explain how changes in workload,
parallel layout, and hardware affect the complete execution.

\postsim{} addresses this need by constructing operator-level execution graphs
for the complete synchronous RL post-training workflow, 
which is the dominant paradigm in production deployments. Runtime batching and parallelization
rules determine the operators, local tensor shapes, and collective tasks within
each role call. This representation explicitly connects roles. For example, after a policy
update, parameter reorganization and transfer produce the weights required by
the next generation. State creation and release are tied to these tasks,
so resident parameters, optimizer state, and caches constrain subsequent work.
A global manager coordinates the resulting dependencies among role calls and progressively
expanded operator directed acyclic graphs (DAGs), using events from adapted
SimAI and LLMServingSim models to advance one execution timeline from which time,
overlap, and memory demand are derived.

We evaluate \postsim{} across dense, MoE, vision-language, and
world-model-based planning workloads. The mean absolute relative errors of
iteration time and peak memory are \ExpectedTimeError{} and
\ExpectedMemoryError{}, respectively. Cross-hardware experiments further test
whether measured operator costs can be scaled using target hardware
specifications. We conduct a study of a 235B MoE model on 512 H200 GPUs,
using time and resource breakdowns from \postsim{} to guide training and generation layouts
under different inter-node bandwidth constraints.

This paper makes three contributions:
\begin{enumerate}
\item An operator-level simulation framework for synchronous 
RL post-training of large models that connects 
generation, scoring, optimization, and publication.
\item A runtime-driven method for constructing operator-level DAGs. 
It derives computation and communication from
batching and parallel layouts, inserts the required parameter reorganization
and transfer tasks, and binds state lifetimes to execution events. 
\item Accuracy evaluation and software--hardware configuration exploration across
models, algorithms, and hardwares, covering time, resources, and hardware
scaling.
\end{enumerate}

\section{Background and Motivation}
\label{sec:background}

\subsection{Limitations of Existing Simulators}

\textbf{Local component simulators:} 
Existing fine-grained simulators usually model training or inference in isolation.
SimAI derives computation and communication from
training parallelization and scheduling rules, gets computation costs from
profiles, and executes collectives through SimCCL and a network
model~\cite{simai}. LLMServingSim models generation requests through
dynamic batching and KV management, combining operator costs with
execution graph simulation~\cite{llmservingsim}. These simulators provide the 
local fidelity needed to model the post-training workflow, but they do not construct the dependencies,
state lifetimes, or layout conversions that connect roles in post-training.

\textbf{Full post-training simulators:} 
Post-training simulators model connections among roles to guide system configuration. 
But they often lack detailed operator-level information needed for precise execution time and resource analysis. 
ReaL constructs a model-function-call graph and uses layer-level
performance and memory models to search
execution plans~\cite{real}. RLinf works at the role/worker level, using
measured time and memory with data-parallel extrapolation to select workflow
placements~\cite{rlinf}. These layer- and role-level simulators provide a 
coarse view of the complete workflow, but they leave finer operator dependencies and
intermediate storage implicit, limiting simulation accuracy 
and preventing fine-grained bottleneck analysis. 
Another approach appears in RLSim, used by
OrchestrRL: it combines a training simulator, a Frontier-based inference
simulator, and a packet-level network simulator extended from
htsim~\cite{orchestrl}. Its code is unavailable and the paper does not detail
the implementation, so we do not analyze its internals. The composition
nevertheless illustrates the feasibility of building a post-training simulator
from specialized component models.

\subsection{Motivation}

Post-training simulation requires evaluating all roles and their interactions together. 
For example, changing the generation
layout can affect its execution time, weight redistribution after an update,
and the memory left for caches. Faster generation may therefore come
with additional transition costs or different capacity constraints.
Times and memory peaks estimated for each role independently cannot establish the net benefit
of that change. We need a view of the complete execution that accounts for
all roles, cross-role data transfers and states. 

Additionally, to explain performance differences across configurations, we need to 
observe how the workload evolves within layers and roles. For example, increasing parallelism alters 
the operator shapes, communication work, and temporary storage on each
device. The resulting benefit depends on how much local computation is
reduced, how much communication is added, and whether the two can overlap.
A single duration for a layer or role call does not capture these effects.
An operator-level representation makes the local work and its dependencies
explicit, reporting the impact of each operator on the overall performance.

This analysis must remain useful as the workflow incorporates additional
model components. Value networks add forward passes and updates, while visual
encoders and world-model calls introduce other computation and data
dependencies. We cannot rebuild a simulator for each workload. So we 
need a common description and global management of data readiness and state lifetimes
from different component models.

These needs motivate
\postsim{}, an extensible operator-level simulator that connects component
execution into complete synchronous RL workflows for performance and resource demand analysis.

\section{PostSim Methodology}
\label{sec:methodology}

\subsection{Architecture Overview and Simulation Workflow}

\begin{figure}[t]
\centering
\includegraphics[width=\columnwidth]{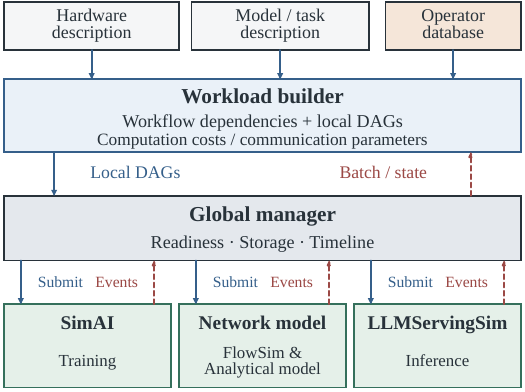}
\vspace{-18pt}
\caption{PostSim architecture. Workflow dependencies and local operator DAGs
connect workload construction, state management, and underlying models.}
\vspace{-8pt}
\label{fig:architecture}
\end{figure}

As shown in Fig.~\ref{fig:architecture}, \postsim{} separates workload building,
global execution management, and underlying simulation models. The workload
builder translates task and hardware descriptions into dependencies among role calls
and local DAGs, which together
describe the complete workload (global DAG).
The local graphs are expanded as the work within each call becomes known. The global manager
uses this representation to submit ready work, maintain shared state, and
connect role calls on one timeline. Adapted SimAI and LLMServingSim models
simulate training and inference, respectively, and return execution events to
the manager. These events report graph completion and the start and completion times
of tasks that change shared state. 
The manager uses them to update data readiness and
memory occupancy and advance dependent work.
A common operator database supplies computation costs to the
builder, while communication tasks carry the information needed by the
underlying network models.

\begin{figure*}[t]
\centering
\includegraphics[width=\textwidth]{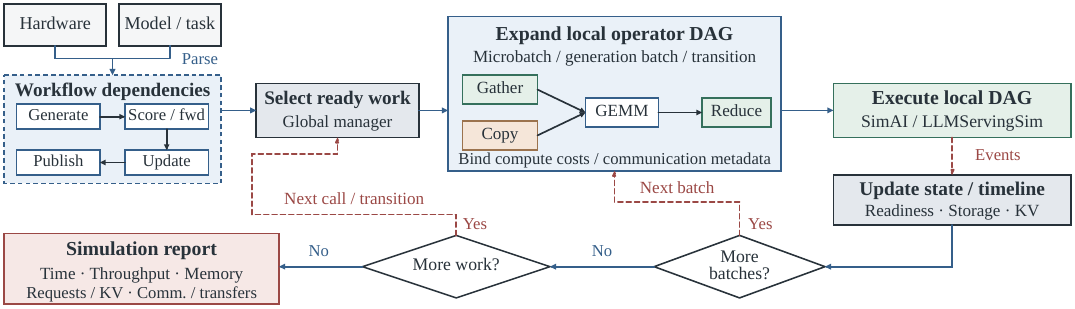}
\vspace{-18pt}
\caption{Simulation workflow. Dependencies among role calls and transitions organize the complete process;
local DAGs are expanded as batches are determined. Backend events drive both
the batch loop within a call and progression to subsequent calls and transitions.}
\vspace{-12pt}
\label{fig:workflow}
\end{figure*}

Fig.~\ref{fig:workflow} follows the resulting construct--execute--update loop.
\postsim{} first reads the two input descriptions to establish model structure,
device mapping, workload, and workflow dependencies. For each ready role call,
the builder expands a training or forward microbatch, or a generation batch into a
local DAG. Transitions such as weight publication are expanded into their own
task graphs. The builder binds computation costs to nodes and records
communication parameters.
The corresponding backend then executes the submitted graph and returns events
that update time, data readiness, and storage. These updates determine which
batch, role call, or transition can run next until the workload finishes. The completed timeline is used
to report iteration times and their breakdown by role call and transition, throughput, KV statistics,
major memory demand, and communication/transfer volumes and times.

\subsection{From Synchronous RL Workloads to Operator DAGs}

Graph construction begins with the role calls required by the selected RL
algorithm. A role is a functional component, such as the actor, reference model,
critic, or generation engine; a role call is one invocation of that component.
The task description establishes dependencies among generation,
scoring, policy/reference forwards, model updates, and publication; PPO adds
value evaluation and critic updates. These dependencies fix
the workflow order. Model structure and the supplied samples
determine the work inside each role call. Training minibatches are divided into
microbatches, while generation batches are chosen by the scheduler. The builder
expands the work in each batch or microbatch into an operator-level DAG.

For each batch or microbatch, the builder follows the model structure to produce the
operator sequence. A Transformer forward expands into normalization, QKV
projections, positional transformations, attention, output projection, and
feed-forward operations. An update call also includes backward computation,
gradient accumulation, and optimizer operations. Each computation node records
the type of operator, tensor shape, numerical precision, and
device type, providing the information needed for cost queries.

Parallelization maps these operators to devices.
Data, tensor, and expert parallelism (DP, TP, and EP) determine which samples,
tensor shards, and experts each device owns. The resulting local shapes define
its computation, while communication groups connect work distributed across
devices. The builder inserts parameter gathers before parameter use, tensor
reductions where partial results must be combined, gradient synchronization
before updates, and expert dispatch before expert computation. Thus, changing
a parallel layout changes both the local operators and the communication
required to execute them.

The tasks and their dependencies form a local DAG $G=(V,E)$. Nodes in $V$
represent computation, collectives, or explicit transfers, with device
assignments and storage actions. Edges in $E$ enforce data and control 
dependencies, such as tensor production before consumption. 
The backend uses these edges and its resource scheduling to
determine task start times. Computation nodes carry bound service costs, whereas collective
and transfer durations are resolved during simulation from their work and
resource contention.

The graph is expanded when the corresponding execution shapes are known.
Training can use the configured epochs, minibatches, and microbatches before
a training call executes. For generation, workload inputs provide request lengths, but
the batches depend on scheduling and KV availability. LLMServingSim therefore
selects a prefill or decode batch, constructs operators for its current shapes
and contexts, and updates requests and cache use after execution. The next
batch is expanded from that updated state~\cite{llmservingsim}. Dependencies among role calls and transitions connect these
local graphs into the complete workflow without requiring all generation
batches to be fixed in advance.

\subsection{State Lifetimes, Readiness, and Transitions}

Task dependencies alone do not determine whether ready work fits in memory.
\postsim{} therefore attaches allocation, readiness, and release events to
the memory objects used by the graph. Sharding and numerical precision
determine parameter, gradient, and optimizer sizes. Their lifetimes may span
multiple role calls, while activations, workspaces, and visual/video features
follow their production and consumption events. \postsim{} counts the physical
allocations live at each event as device $r$'s peak major memory demand:
\begin{equation}
 M_r^{\mathrm{peak}}=\max_t\sum_{s\in\mathcal{L}_r(t)} b_s,
 \label{eq:memory}
\end{equation}
where $\mathcal{L}_r(t)$ is the set of live physical allocations and $b_s$ is
the allocation size. Separate role copies contribute separately, while views
of the same allocation contribute once. This rule also distinguishes KV
reservation from active pages: the reservation occupies physical memory, and
active pages describe its use without adding a second allocation.

The manager applies this memory accounting when advancing execution. A task
can start only after its inputs and execution resources are ready and its
required allocations fit. Completion exposes outputs and releases objects
whose lifetimes end, enabling dependent work without imposing a barrier on
unrelated tasks. State retained after one role call continues to consume
capacity during later calls. As a result, two roles that fit individually may
be infeasible in one workflow; \postsim{} identifies when this happens and
which objects coexist.

Transitions between role calls connect data readiness and state lifetimes across roles.
For weight publication, the training and generation layouts determine the
parameter aggregation, conversion, and transfer tasks placed between an update
and the next generation call. Their completion makes the new weights available
and releases temporary buffers. Cache release and restoration likewise update
capacity and readiness along the timeline.

\subsection{Computation and Communication Costs}

Graph construction determines what each device computes; the operator database
supplies the corresponding service time. All workloads query the same database 
by kernel implementation, precision, and tensor shape.
An exact match on the reference device uses its measured cost directly. For
other shapes or hardware, \postsim{} follows SimAI's use of measured kernels
and hardware specifications~\cite{simai}: it selects nearby compatible
measurements as anchors and scales their costs by the change in work and
hardware capability. For query $q$ and anchor $a$, the basic relation is
\begin{align}
 R(x,h)&=\max\left(\frac{F_x}{P_{h,x}},\frac{B_x}{H_h}\right),\label{eq:roofline}\\
 \widehat{T}_q&=t_0+(T_a-t_0)
 \frac{R(q,h_q)}{R(a,h_a)}\frac{\eta_{h_a}}{\eta_{h_q}},\label{eq:scaling}
\end{align}
where $F_x$ and $B_x$ denote operation count and memory traffic, $P_{h,x}$ is
hardware throughput, and $H_h$ is
high-bandwidth memory (HBM) bandwidth. The terms $\eta_{h_q}$ and
$\eta_{h_a}$ denote the execution efficiency of the target and reference
hardware, supplied as one efficiency factor per GPU type in
the hardware description to simplify the input. The efficiency ratio accounts for differences in 
realized execution efficiency. The ratio of $R$ values scales the measured cost
$T_a$ according to the dominant computation or memory demand. 
The term $t_0$ represents the fixed kernel overhead. Estimates from nearby anchors are then
weighted to obtain the query cost. 
Cross-hardware scaling supports trend analysis and post-training configuration
exploration when the target GPU is unavailable.

Communication tasks specify message sizes, participants, and hardware paths.
Training collectives and cross-GPU parameter aggregation for weight publication use
SimAI's SimCCL with FlowSim~\cite{flowsim}; generation collectives use
LLMServingSim's ASTRA analytical network model. Other transfer operations,
such as CPU--GPU data movement, use separate analytical models based on data
volume and hardware link parameters; concurrent transfers sharing a host path
share its available bandwidth. Data conversion and tensor reordering are modeled 
as computation nodes. Their completion makes the data available to 
dependent tasks and updates the corresponding memory state.

\section{Experimental Evaluation}
\label{sec:evaluation}

\subsection{Accuracy of Time Cost Predictions}

The experiments cover 38 configurations in four workload families.
Table~\ref{tab:workloads} summarizes the models, datasets
and configuration axes. Configuration IDs in the figures denote different
post-training settings, including the model, TP/EP degrees, sample count,
RL algorithm, and hardware configuration. The runs use verl synchronous execution with
distributed training and vLLM generation~\cite{verl,vllm}. Dense, MoE, 
and VLM cases use two or four H200 GPUs; planning cases use three or four. 

We compare with ReaL and the independent combination
\stagebaseline{}. ReaL uses its layer-level estimator, parameter
reallocation planner, and memory model. The combined baseline uses SimAI 
for training and LLMServingSim for inference to verify that simply 
adding independent training and inference simulation results fails to capture 
the full post-training workflow. 
Both baselines only cover 26 dense and MoE configurations, because their
interfaces cannot describe the complete visual and world-model workflows. 

\begin{table}[t]
\caption{Evaluation workloads and configuration axes.}
\vspace{-4pt}
\label{tab:workloads}
\centering\footnotesize
\setlength{\tabcolsep}{3pt}
\begin{tabularx}{\columnwidth}{@{}>{\raggedright\arraybackslash}p{0.14\columnwidth}>{\raggedright\arraybackslash}p{0.29\columnwidth}>{\raggedright\arraybackslash}p{0.24\columnwidth}>{\raggedright\arraybackslash}X@{}}
\toprule
Family & Models & Datasets & Main variations \\
\midrule
Dense & Qwen3-8B/32B, Llama-3.1-8B~\cite{qwen3,llama3} & GSM8K~\cite{gsm8k}, MATH~\cite{math} & Samples, microbatch size, token lengths, DP/TP, algorithms \\
MoE & Qwen3-30B-A3B & GSM8K & DP/TP/EP, samples, algorithms \\
VLM & Qwen3-VL-8B~\cite{qwen3vl} & Geometry3K~\cite{geometry3k}, NExT-QA~\cite{nextqa} & Images, frames, TP, algorithms \\
World model & Qwen3-VL + iVideoGPT~\cite{ivideogpt} & BAIR~\cite{bair} & Action steps, predicted frames, replicas \\ 
\bottomrule
\end{tabularx}
\vspace{-8pt}
\end{table}

Each point represents one complete iteration. We use its actual sample lengths,
media shapes, and world-model call counts for simulation and report absolute percentage error,
$|T_{\mathrm{sim}}-T_{\mathrm{run}}|/T_{\mathrm{run}}$, and its mean.

\begin{figure}[t]
\centering
\includegraphics[width=\columnwidth]{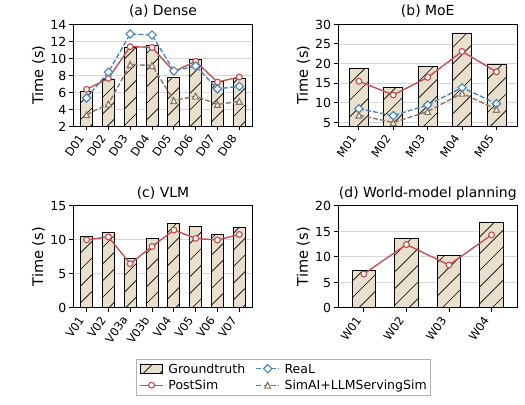}
\vspace{-18pt}
\caption{Iteration time accuracy: actual iteration times versus simulator estimates; eight of the 21 dense-model configurations are shown for clarity; the remaining results are similar. } 
\vspace{-6pt}
\label{fig:timing}
\end{figure}

Fig.~\ref{fig:timing} compares the four workload families. The mean iteration-time
errors are 5.74\% for all dense model configurations, 14.34\% for MoE, 9.08\% for VLM, and
12.94\% for world-model-based planning. The mean over all
38 H200 configurations is \ExpectedTimeError{}, with a maximum of 18.70\%.
The pairwise ranking accuracies (same predictions receive half credit) are 92.86\% for dense, 100\% for MoE, 89.29\% for VLM, and 100\% for planning, 
indicating that it largely preserves the relative order of different configurations.
For the 26 configurations supported by baselines, \postsim{} has 7.40\%
mean error, compared with 20.79\% for ReaL and 41.66\% for
\stagebaseline{}. The combination underestimates every case;
ReaL improves on it but retains large errors. For case D02 (Qwen3-8B GRPO with 32 
samples and training microbatch size two), errors for
generation, old-policy forward, reference forward, actor update,
and weight publication are 8.13\%, 4.18\%, 2.18\%, 6.34\%, and 2.83\%. 
PostSim captures the detailed behaviors of role calls and weight publication as well as the complete
iteration, whose error is 0.90\%.

\subsection{Accuracy of Memory and Communication Cost Predictions}

\begin{figure}[t]
\centering
\includegraphics[width=\columnwidth]{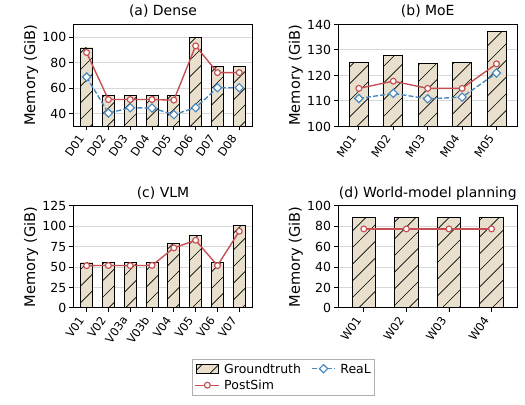}
\vspace{-18pt}
\caption{Largest per-GPU memory peak accuracy: sampled process occupancy versus simulator estimates; the dense configurations are same with Fig.~\ref{fig:timing}. }
\vspace{-2pt}
\label{fig:resources}
\end{figure}

We compare the same 38 H200 configurations with resource
observations. 
Fig.~\ref{fig:resources} compares the largest
per-GPU memory peaks for representative cases. Mean peak-memory
error across all 38 configurations is \ExpectedMemoryError{}. The family
means are 6.35\%, 8.18\%, 6.43\%, and 12.76\% for dense, MoE, VLM, and
planning. Pairwise ranking accuracies are 92.55\% for dense, 95.00\% for MoE, and 96.43\% for VLM. 
The ledger in \postsim{} captures the major model and optimizer
states and KV cache use (KV active-use peak error is 3.94\%) while underestimating total process
occupancy. Across the 156 rank/role state checks, parameter and Adam tensor
bytes differ by at most 0.0152\%; the major peak-memory gap arises from effects unmodeled in 
\postsim{}, including runtime context, retained allocator space, and library buffers.

ReaL's mean error in memory is 20.34\% over 26 supported cases, compared with
6.71\% for \postsim{} on the same cases. The combination does not 
provide a complete-workflow memory peak, as its SimAI training interface does 
not report memory usage. Neither baseline supplies the complete
communication metric used below.

Communication is evaluated on a representative 2-H200-NVL Qwen3-8B GRPO
iteration with eight responses, training microbatch size one,
generation TP2, and reference/KL. We compare communication events from the network model with NCCL GPU traces.
For each collective, we intersect its two rank intervals, then take the union 
for each role call or transition and collective type. This measures common communication-active
time, including protocol and local processing.

\begin{table}[t]
\caption{Communication-active time error on the two-GPU run.}
\vspace{-4pt}
\label{tab:communication}
\centering\small
\begin{tabular}{@{}llr@{}}
\toprule
Role call / transition & Collective & Error \\
\midrule
Old-policy forward & AllGather & $11.83\%$ \\
Reference forward & AllGather & $11.34\%$ \\
Actor update & AllGather & $7.46\%$ \\
Actor update & ReduceScatter & $1.80\%$ \\
Weight publication & AllGather & $2.11\%$ \\
\bottomrule
\end{tabular}
\vspace{-8pt}
\end{table}

Table~\ref{tab:communication} gives a duration-weighted absolute error of
6.42\% for these collectives. The AllGather, ReduceScatter,
and publication-gather counts from \postsim{} match the trace;
reference host-to-device bytes differ by 0.0077\%. Together, these results
verify the accuracy of the simulated communication workload and its execution time.

\subsection{Cost Scaling and Cross-Hardware Accuracy}
\label{sec:scaling}

We first examine accuracy with the measured H200 operator database, then
evaluate how accuracy changes when its costs are scaled to another GPU.
The reference database contains \CostRecordCount{} H200 runtime keys.
The operator tests use \HoldoutCount{} independent H200 test points and 1,281
RTX 3080 Ti test points, spanning GEMM, 
normalization, conversion and sampler
operations. For each kind of operator, we average the
absolute percentage errors across its test points and take the median of
these class averages as the overall operator-cost error. 

On H200, the measured database gives an operator-cost error
of \LocalOperatorError{}. 
With cross-hardware scaling to RTX 3080 Ti, the operator-cost
error rises to \CrossHardwareOperatorError{}. The target platform consists
of four NVIDIA GeForce RTX 3080 Ti GPUs. 
We evaluate complete-iteration accuracy using
TinyLlama-1.1B on GSM8K with 
GRPO, reference/KL, and generation TP2/DP2.
We compare an eight-sample short-response (128 tokens) case, a
sixteen-sample variant, and a longer-response (512 tokens) variant using their actual output
lengths.
All computation costs come from the fixed H200 database through scaling.
The iteration-time errors are $13.66\%$, $11.99\%$, and $15.74\%$.
These results show that the local scaling
errors do not translate directly into equally large whole-iteration errors, which 
are acceptable for configuration exploration without rebuilding the database on the target hardware.

For evaluated configurations in this section, complete simulation runs
typically require on the order of ten minutes of wall-clock time and a few
GiB of peak process memory. These costs grow with model and cluster size:
the 235B MoE configurations targeting 512 H200 GPUs in
Section~\ref{sec:dse} typically require about ten hours and tens of GiB.
Most of the cost comes from SimAI, LLMServingSim, and FlowSim, while
\postsim{}'s coordination layer adds relatively little overhead.

\section{Configuration Space Exploration}
\label{sec:dse}

Having evaluated simulation accuracy, we use \postsim{} to study how training
and generation EP should be combined for Qwen3-235B-A22B on 512 H200 GPUs
under different inter-node bandwidth constraints. EP changes local expert
residency, operator batch sizes, and token communication. Training and
generation layouts also determine the parameter reorganization needed for
publication, a concern highlighted by HybridFlow and NCCL M2N~\cite{verl,ncclm2n}.
We therefore select the two EP configurations jointly, using complete-iteration
time as the objective within each given bandwidth budget.

The workload is synchronous GRPO with reference/KL on 64 eight-GPU nodes
following DGX H200 specifications~\cite{dgxh200}. Each iteration uses 256 prompts
with eight responses each, with 1,024 input and 512 output tokens per sample.
Training and generation both use TP2.

We sweep training EP $\{32,64,128\}$ and generation EP $\{8,16,32,128\}$
with 100/200/400~Gb/s unidirectional inter-node ports (one per GPU, eight per node).
Each GPU's intra-node traffic shares a 450~GB/s NVSwitch port per direction.
Topology and mapping remain fixed; other parallel groups and engine counts
follow from cluster size, TP, and EP.

\begin{figure}[t]
\centering
\includegraphics[width=\columnwidth]{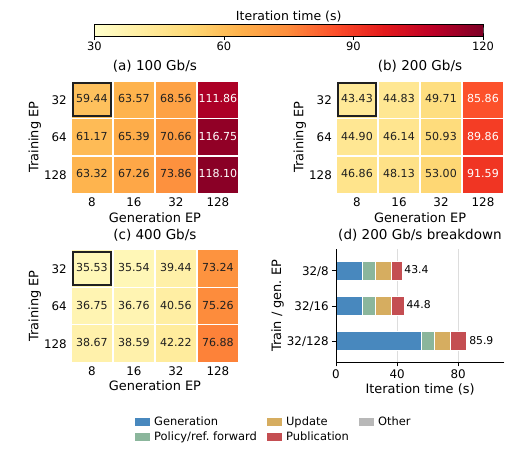}
\caption{Iteration time under three bandwidth constraints, with a shared
color scale. Outlined cells mark the minimum at each bandwidth. 
Panel (d) breaks down three configurations
at 200~Gb/s, labeled by training/generation EP. All times are in seconds.}
\label{fig:ep-bandwidth}
\end{figure}

The simulation results in Fig.~\ref{fig:ep-bandwidth} support three
conclusions for EP selection under different bandwidth constraints.

\textbf{(1) Larger EP saves memory but can increase execution time.}
At 400~Gb/s with generation EP8, increasing training EP from 32 to 128
reduces the per-GPU memory peak from 131.75 to 111.93~GiB, but raises
iteration time from 35.53 to 38.67~s, or 8.8\%. Wider expert partitioning
reduces local state residency, while the forward and update paths become
slower. Generation also depends on communication locality: EP8 fits within
an eight-GPU node, whereas larger groups span nodes under the fixed mapping.
At the 400~Gb/s bandwidth and training EP128, generation EP128 takes 52.89~s for generation, compared with
17.31~s for EP8. Thus, increasing EP should be weighed against its execution
cost when additional memory headroom is needed.

\textbf{(2) Training and generation EP must be selected jointly with
publication cost.}
At 200~Gb/s with training EP32, increasing generation EP from 8 to 16
reduces generation time from 17.31 to 16.92~s. However, publication grows
from 6.87 to 8.65~s, outweighing the generation improvement and increasing
iteration time from 43.43 to 44.83~s, or 3.2\%. Publication reorganizes
and distributes updated parameters between the two layouts, so its cost
depends on both EP choices. Selecting by generation and update alone
would favor EP16, whereas the complete workflow favors EP8. This reversal
shows why the fastest individual role need not yield the fastest
post-training iteration.

\textbf{(3) Intra-node generation limits the gains from higher inter-node bandwidth.}
For training EP32 and generation EP8, increasing the port rate from 100 to
400~Gb/s reduces iteration time from 59.44 to 35.53~s, or 40.2\%, by
accelerating the forwards, update, and publication. Generation remains at
17.31~s because its communication stays within a node. Its share of the
iteration therefore rises from 29.1\% to 48.7\%, limiting the benefit of
further inter-node bandwidth increases. 

\section{Conclusion}
\label{sec:conclusion}

\postsim{} simulates synchronous RL post-training for large models by
linking runtime operator DAGs, state lifetimes, and role transitions on one timeline.
Across 38 H200 configurations, mean iteration-time and peak-memory errors
are \ExpectedTimeError{} and \ExpectedMemoryError{}. On 26 common cases,
time errors are 7.40\% for \postsim{}, 20.79\% for ReaL, and 41.66\% for
\stagebaseline{}. Scaling H200 operator costs yields a mean iteration-time
error of \CrossHardwareIterationError{} across three RTX 3080 Ti configurations.
For a 235B MoE model on 512 H200 GPUs, \postsim{} identifies bottlenecks
and guides EP selection to improve post-training efficiency.

\clearpage
\IEEEtriggeratref{10}

\end{document}